\documentclass[fleqn,10pt]{wlscirep}
\usepackage[utf8]{inputenc}
\usepackage[T1]{fontenc}
\usepackage{array}
\usepackage{url}
\title{Recovering global lunar curvature from terrestrial stereo images with photogrammetry using the Earth as a stereoscope}

\author[1,+]{Yufeng Zhao}
\author[2,+]{Zineb Igrouane}
\author[3]{Uwe Alberti}
\author[2]{Eduard Mai}
\author[4]{Mario Koch}
\author[2,5,6]{Christian Franke}
\author[2,*]{Andreas Walter Stark}

\makeatletter
\@namedef{@sep2}{,\ }
\makeatother

\affil[1]{Massachusetts Institute of Technology, Cambridge, MA 02139, USA}
\affil[2]{Institute of Applied Optics and Biophysics, Friedrich Schiller University Jena, Jena, 07741, Germany}
\affil[3]{Friedrich Schiller University Jena, Jena, 07741, Germany}
\affil[4]{Friedrich-Schiller-Gymnasium Weimar, Weimar, 99423, Germany}
\affil[5]{Jena Center for Soft Matter, Friedrich Schiller University Jena, Jena, 07743, Germany}
\affil[6]{Abbe Center of Photonics, Friedrich Schiller University Jena, Jena, 07743, Germany}

\affil[+]{These authors contributed equally to this work and share first authorship.}
\affil[*]{andreas.stark@uni-jena.de}


\begin{abstract}
Photographs of the Moon connect astronomical observation with three-dimensional measurement. We investigate whether ground-based images acquired with commercially available telescopes can recover its global curvature. We consider three observing configurations: distant sites several hours apart, the same site at different times, and distant sites observing nearly simultaneously. Image correspondences are determined using Sobel-vector normalized cross-correlation with a 51 × 51-pixel window and triangulated using nominal camera parameters and configuration-specific viewing geometry. For time-separated observations, the geometry is based on ephemerides; for Boston–Santiago, on the site baseline, known lunar radius, and measured image radii. We first examine one image pair per configuration, using Boston–Santiago pair 11 within the geometry established for the sequence, and then combine correlation evidence from 21 Boston–Santiago pairs. For quality-selected points, the radial root-mean-square residual is 33 km for pair 11 and 24 km for 21 pairs, with fewer points retained in the latter. Time-separated observations show greater distortions. Our results demonstrate recovery of large-scale lunar curvature, but not reliable topography or an independent measurement of lunar size or distance. The documented workflow offers users a starting point for reconstructing the Moon from their own image pairs.
\end{abstract}
\begin{document}

\flushbottom
\maketitle
%
%
\thispagestyle{empty}

\section*{Introduction}
\label{sec:introduction}

The Moon is a familiar sight and a starting point for questions that extend far beyond the night sky. Its changing appearance and the surface features visible even by eye and through small telescopes inspire curiosity about the structure of celestial bodies and how their spatial properties can be measured \cite{de1860report,gonzalez2017observatory,cenadelli2009international,cenadelli2016geometry,boatwright2024shape,smith2010lunar}. A photograph reveals many details of the lunar surface, but their three-dimensional arrangement initially remains an interpretation of a two-dimensional image. Can such photographs also yield a three-dimensional point cloud in which the Moon's large-scale curvature becomes measurable?\newline
This question connects observational astronomy with photogrammetry. Both use information from different viewing directions to establish spatial relationships. In stereophotogrammetry \cite{hartley2003multiple,luhmann2023close}, corresponding image features are identified, and their three-dimensional positions are determined from the geometry of the associated viewing rays. Terrestrial photogrammetry \cite{remondino2006image,westoby2012structure} and close-range photogrammetry \cite{luhmann2023close,heist2016high,gentsch2026uv,stark2025telecentric} use this principle to measure objects across a wide range of sizes. The approach combines an intuitive geometric foundation---triangulation---with camera calibration, image processing, and numerical analysis. This combination offers an opportunity to transfer methods developed for technical shape measurement to images of a familiar astronomical object.
Scientific knowledge of the Moon's shape extends far beyond what can be recovered from simple terrestrial observations. Orbital imagery \cite{boatwright2024shape} and laser altimetry \cite{smith2010lunar} provide detailed descriptions of its surface. The motivation for reconstruction using commercially available telescopes therefore lies primarily in making the measurement principle accessible and lowering the barrier to entry: images acquired individually or collaboratively can help explain how spatial information is obtained, which inputs are required, and where the limits of the analysis lie. An openly documented workflow can thus provide a practical introduction to both astronomical observation and photogrammetric measurement.
Applying this approach to the Moon presents particular challenges. Even widely separated observing sites on Earth provide a small baseline relative to the lunar distance. The resulting differences in viewing direction, and the image displacements caused by differences in surface depth, are correspondingly small. Limited image resolution, atmospheric seeing, and uncertainties in camera geometry complicate the measurement of these displacements. Observations acquired at different times introduce additional changes in viewing geometry and illumination. A clearly recognizable feature in an individual image therefore does not necessarily support a three-dimensional reconstruction of comparable accuracy.
In this study, we investigate three practical acquisition scenarios: an image pair obtained from two widely separated sites several hours apart (Apolda, Germany, and Clifton Springs, Australia), a time-separated image pair from a single site (Apolda, Germany), and a sequence of nearly simultaneous image pairs acquired from two sites in connection with a lunar eclipse (Boston, USA, and Santiago, Chile) \cite{zhao_stereoscope}. Only frames acquired before the lunar disk entered Earth's umbra
were selected for the analyses presented here. The observations were obtained with commercially available telescopes. A common image-based correspondence approach combines these datasets with supplied camera parameters and configuration-specific viewing geometries; for the Boston--Santiago sequence, the viewing geometry is computed within the Python workflow \cite{moon_stereo_data_code}. We first compare one image pair from each observing configuration, using anchor pair 11 for Boston--Santiago. For the image sequence, we then examine how combining multiple pairs and changing the correlation-window size affect the reconstruction.
The role of geometric prior information is an explicit part of the method. For the time-separated datasets, ephemerides provide information about the observers' positions relative to the Moon \cite{jpl_horizons}. For the Boston--Santiago sequence, the viewing geometry is instead constructed within the Python workflow from the adopted site baseline, nominal camera parameters, the known lunar radius, and the lunar image radii measured in the anchor pair. The reconstructed coordinates and observer-to-center distances therefore depend on these inputs. Agreement with distance information used to establish the viewing geometry does not constitute an independent distance measurement. For the Boston--Santiago sequence, agreement of the fitted radius with the adopted lunar radius likewise does not constitute an independent validation of lunar size. Individual surface points are nevertheless obtained by triangulating image correspondences, without projecting them onto a prescribed spherical surface or elevation model. A sphere with a freely fitted center and radius is subsequently used to characterize the reconstructed point clouds. \newline
Our aim is to demonstrate the possibilities and limitations of recovering global lunar curvature from accessible observations. We distinguish between the complete candidate point cloud and the subset that satisfies predefined quality criteria. The analysis addresses large-scale shape; we do not claim to reliably resolve lunar topography with the datasets examined here. By providing the images, processing code, and documented geometric inputs \cite{moon_stereo_data_code}, we seek to make the path from image to spatial measurement reproducible. The work is intended for readers in astronomy and photogrammetry, as well as those whose starting point is simply a fascination with the Moon.

\section*{Results}

\subsection*{Three observational configurations}
\begin{figure}[htbp]
    \centering
    \includegraphics[
        width=\linewidth,
        height=0.78\textheight,
        keepaspectratio
    ]{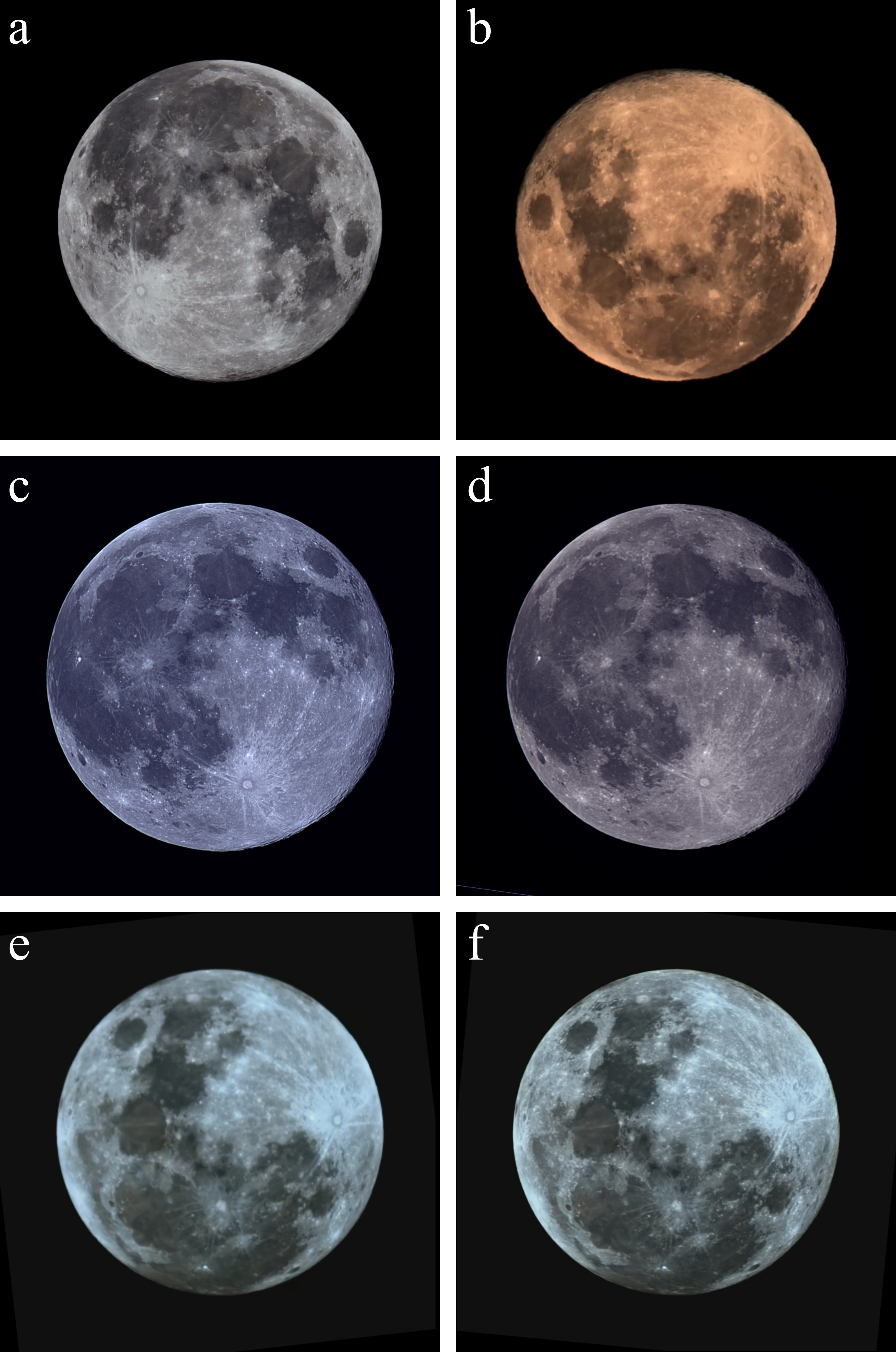}
    \caption{Lunar images used in the three observing configurations. Cropped images from (a) Apolda and (b) Clifton Springs, acquired 6~h~04~min apart; (c,d) the single-site observations, acquired 10~h~22~min apart; and (e) Boston and (f) Santiago, showing anchor pair 11 of the 21-pair sequence. The panels illustrate differences in image appearance and orientation. Displayed image sizes are for visualization and do not define a common angular scale.}
    \label{fig:observations}
\end{figure}

The three datasets represent different ways of obtaining two views of the Moon from Earth (Fig.~\ref{fig:observations}). The Apolda--Clifton Springs pair combines observations from Germany and Australia acquired 6~h~04~min apart. The single-site dataset comprises an evening and a morning observation acquired 10~h~22~min apart from the same observing location. The Boston--Santiago dataset consists of 21 nearly simultaneous image pairs selected from two video recordings. Figure~\ref{fig:observations}e,f shows anchor pair 11 of this sequence. The three configurations are first compared using correspondence information from one image pair each; the Boston--Santiago anchor-pair result uses the geometry and initial correspondence predictions established for the sequence.
The images differ in orientation, color, contrast, and apparent sharpness, but retain recognizable surface features shared between the corresponding views. All three datasets were processed using Sobel-vector normalized cross-correlation with a \(51 \times 51\)-pixel support window and the camera parameters and viewing geometry described in Methods. For the initial Boston--Santiago comparison, only the correspondence profile from anchor pair 11 was used; the effect of combining profiles from 21 pairs was evaluated separately. The processing steps and acceptance criteria are described in Methods.\newline

\begin{figure}[htbp]
    \centering
    \includegraphics[
        width=\linewidth,
        height=0.78\textheight,
        keepaspectratio
    ]{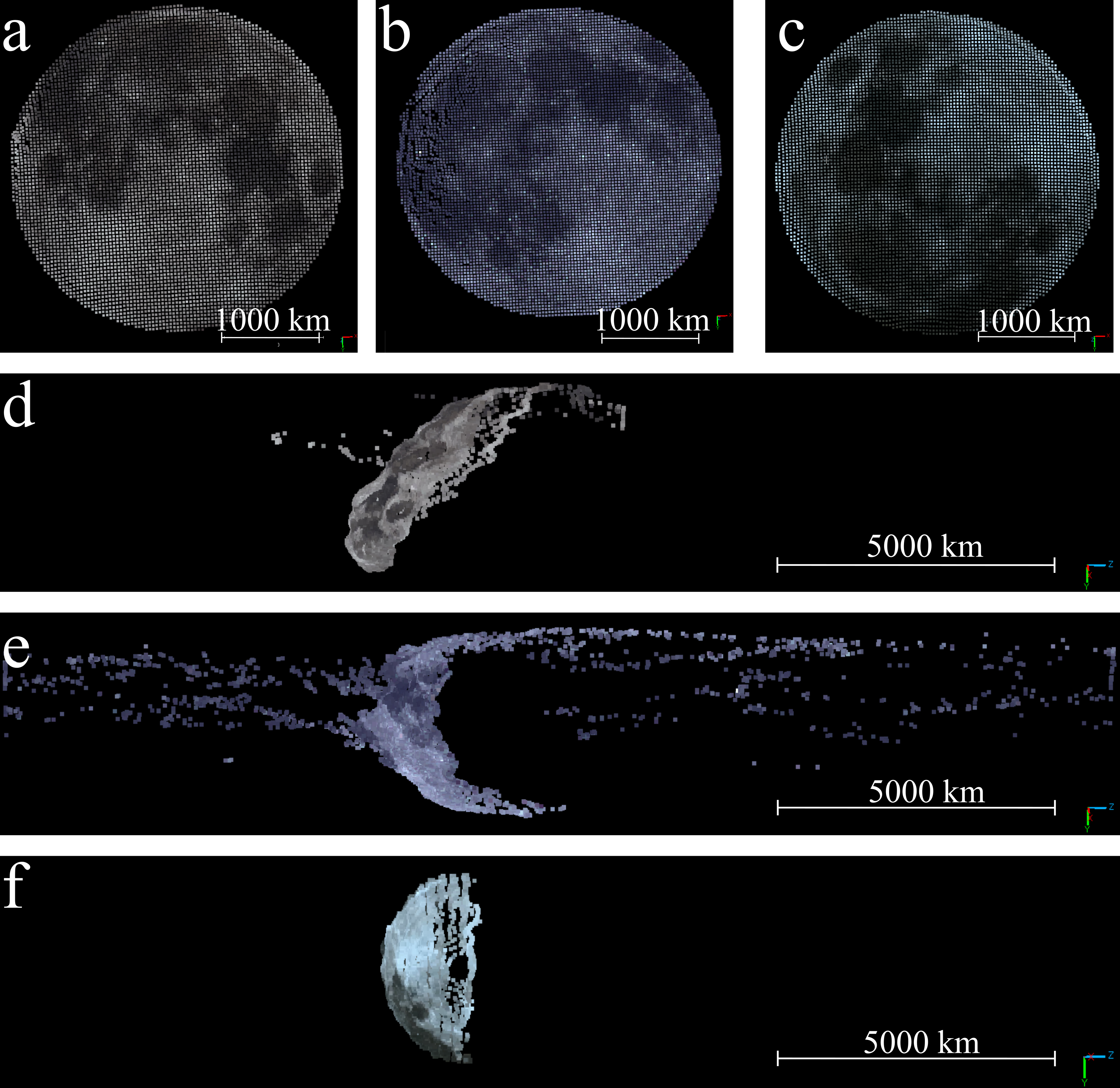}
    \caption{Frontal and side views of the reconstructed candidate point clouds. Panels (a--c) show frontal views of the single-pair reconstructions from Apolda--Clifton Springs, the single-site Apolda pair, and Boston--Santiago anchor pair 11, respectively. Panels (d--f), arranged vertically below, show the corresponding side views, revealing the recovered depth structure and displaced candidates. Colors are sampled from the source images and do not encode matching confidence or height. All candidate points are displayed. Quantitative results for both point sets are reported in Table~\ref{tab:main_results}. Scale bars represent 1,000~km in panels (a--c) and 5,000~km in panels (d--f). Point clouds were rendered using CloudCompare v2.13.2.}
    \label{fig:reconstructions}
\end{figure}

The reconstructed candidate clouds retain the recognizable appearance of the lunar disk when viewed from the front (Fig.~\ref{fig:reconstructions}a--c). Their point colors are sampled from the source images and provide a visual connection between the photographs and the reconstructed coordinates. The side views reveal substantial differences that are less apparent in the frontal projections (Fig.~\ref{fig:reconstructions}d--f). The Boston--Santiago cloud forms a comparatively compact curved surface, whereas the two time-separated datasets contain stronger distortions and displaced points. These views demonstrate why a recognizable lunar texture alone is insufficient to establish the quality of a three-dimensional reconstruction.

Table~\ref{tab:main_results} summarizes the point counts, freely fitted radii, and radial residuals for the complete candidate clouds and their trusted subsets.

\begin{table}[htbp]
\centering
\caption{Sphere-fit results for the three single-pair observing configurations and the 21-pair Boston--Santiago extension, using a \(51 \times 51\)-pixel NCC support window.}
\label{tab:main_results}

\begingroup
\small
\setlength{\tabcolsep}{3pt}
\renewcommand{\arraystretch}{1.2}

\begin{tabular}{@{}llrrrrr@{}}
\toprule
Configuration &
Point set &
Points &
\shortstack{Radius\\(km)} &
\shortstack{Signed radius\\difference (km)} &
\shortstack{Radial RMS\\(km)} &
\shortstack{95th-percentile\\absolute residual (km)} \\
\midrule

\shortstack[l]{Apolda--\\Clifton Springs} &
All candidates & 7,176 & 2,609.9 & +872.5 & 170.5 & 247.4 \\

&
Trusted & 342 & 2,197.1 & +459.7 & 152.3 & 392.3 \\

\addlinespace

\shortstack[l]{Single site\\(Apolda--Apolda)} &
All candidates & 8,286 & 3,834.6 & +2,097.2 & 1,251.1 & 2,695.1 \\

&
Trusted & 2,293 & 1,757.6 & +20.2 & 109.8 & 206.4 \\

\addlinespace

\shortstack[l]{Boston--Santiago\\pair 11} &
All candidates & 7,319 & 1,705.1 & $-32.3$ & 36.7 & 72.9 \\

&
Trusted & 1,306 & 1,697.7 & $-39.7$ & 33.3 & 64.3 \\

\addlinespace

\shortstack[l]{Boston--Santiago\\21 pairs} &
All candidates & 7,319 & 1,696.5 & $-40.9$ & 37.7 & 74.1 \\

&
Trusted & 372 & 1,715.9 & $-21.5$ & 23.9 & 45.7 \\

\bottomrule
\end{tabular}

\par\medskip
\begin{minipage}{\linewidth}
\footnotesize
Signed radius difference is the fitted radius minus 1,737.4~km. For the Boston--Santiago sequence, this reference radius also enters the construction of the viewing geometry; agreement therefore does not constitute an independent measurement of lunar size. A sphere with a free center and radius was fitted separately to each point set. Radial RMS and the 95th-percentile absolute residual were calculated without fitting weights over all points in the stated set. ``Trusted'' denotes acceptance under the matching-quality and geometric-consistency criteria applicable to each processing branch, rather than independent confirmation of correspondence correctness. RMS and percentile values describe different aspects of the residual distribution and need not rank point sets identically. Signed radius differences were calculated before rounding. The Boston--Santiago pair-11 and 21-pair results share the geometry and initial correspondence predictions established for the sequence; the pair-11 result uses one contributing NCC profile rather than a fully independent single-pair initialization.
\end{minipage}

\endgroup
\end{table}

\subsection*{Dependence on observing configuration and point selection}

The single-site reconstruction (Apolda--Apolda) showed the largest difference between the complete candidate cloud and the trusted subset. A sphere fit to all 8,286 candidates yielded a radius of 3,834.6~km, 2,097.2~km above the reference radius, with a radial RMS of 1,251.1~km, consistent with the extensive depth outliers visible in Fig.~\ref{fig:reconstructions}e. Only 2,293 candidates (27.7\%) met the trusted criteria. This subset yielded a radius of 1,757.6~km, approximately 20.2~km or 1.2\% above the reference radius, with a radial RMS of 109.8~km and a 95th-percentile radial residual of 206.4~km, corresponding to about 6\% and 12\% of the reference radius, respectively. The global radius estimate from this dataset therefore depended strongly on correspondence selection, and the small radius offset of the trusted subset did not reflect comparable accuracy for individual reconstructed points.\\
The Apolda--Clifton Springs reconstruction remained substantially biased after quality selection. Its trusted-point radius was 2,197.1~km, exceeding the reference by 459.7~km or 26.5\%, with a radial RMS of 152.3~km. The complete candidate cloud yielded a still larger radius of 2,609.9~km. This case illustrates that a curved reconstruction and a comparatively moderate residual about its fitted sphere can coexist with a substantial difference from the reference radius.\\
Among the three single-pair configurations evaluated with a \(51 \times 51\)-pixel support window, Boston--Santiago anchor pair 11 produced the lowest radial RMS for both point sets. Its complete candidate cloud yielded a radius of 1,705.1~km and a radial RMS of 36.7~km; the trusted subset yielded a radius of 1,697.7~km and a radial RMS of 33.3~km. Extending the Boston--Santiago analysis to 21 pairs, the complete candidate cloud yielded a radius of 1,696.5~km and a radial RMS of 37.7~km. The trusted subset yielded a radius of 1,715.9~km and a radial RMS of 23.9~km. The fitted radii were therefore approximately 40.9~km (2.4\%) and 21.5~km (1.2\%) below the reference radius, respectively, and differed from each other by 19.4~km. For the 21-pair result, quality selection was associated with lower radial scatter and a fitted radius closer to the adopted reference, while retaining 5.08\% of the candidates. Compared with anchor pair 11, the trusted 21-pair subset had a lower radial RMS (23.9 versus 33.3~km) but fewer retained points (372 versus 1,306); the candidate-cloud RMS did not decrease (37.7 versus 36.7~km). The accepted point sets differ, so this comparison does not isolate improvements at identical surface locations. For anchor pair 11, quality selection reduced the radial RMS (36.7 to 33.3~km) but moved the fitted radius farther from the adopted reference (a signed difference of $-32.3$ to $-39.7$~km); the 21-pair result showed the opposite direction in radius agreement ($-40.9$ to $-21.5$~km). These changes describe the selected subsets rather than an improvement in every reconstructed point. Because the adopted lunar radius also enters the viewing geometry, the closer radius agreement is not an independent validation of lunar size.
For the trusted-point fits, the distances from the two modeled observer positions to the fitted sphere center were 380,339.9 and 383,303.5~km for Apolda--Clifton Springs, 351,568.4 and 354,421.6~km for the single-site pair, and 374,110.3 and 374,165.5~km for Boston--Santiago pair 11. The corresponding 21-pair values were 374,145.0 and 374,199.7~km. These are outputs conditional on the calculated viewing geometry and are reported as geometric consistency measures, rather than independent determinations of lunar distance.\\
Taken together, the datasets show different levels of recovery of large-scale lunar shape. The Boston--Santiago single-pair reconstruction yielded the lowest radial residuals among the three single-pair cases; the 21-pair extension reduced the trusted-subset residuals further, whereas the time-separated datasets showed greater radial scatter. The single-site dataset was particularly sensitive to point selection, while Apolda--Clifton Springs retained a substantial radius deviation after selection. Radius agreement, radial scatter, and point retention therefore describe distinct aspects of reconstruction quality. The reported residuals characterize agreement with a fitted global shape; they do not establish reliable recovery of local lunar topography.

\section*{Discussion}

The results demonstrate an accessible route from terrestrial photographs to a three-dimensional representation of lunar-scale curvature using stereophotogrammetry. Images acquired with commercially available telescopes contain correspondence information that can be combined with camera parameters and viewing geometry to recover spatial structure. The frontal and side views illustrate both the appeal and the limitations of this approach: recognizable lunar texture can coexist with substantial depth distortions. Evaluating the recovered geometry therefore requires more than visual agreement with the source photographs.\\
Among the three single-pair configurations evaluated with a \(51 \times 51\)-pixel correlation window, Boston--Santiago anchor pair 11 produced the lowest radial RMS for both point sets (36.7~km for all candidates and 33.3~km for the trusted subset). Extending this analysis to 21 pairs lowered the trusted-subset RMS to approximately 24~km, while the number of retained points decreased from 1,306 to 372; the full candidate-cloud RMS remained approximately 38~km. Because the accepted points differ, the lower trusted-subset RMS reflects both profile fusion and point selection, not necessarily improved estimates at identical locations. The 21-pair complete candidate cloud and trusted subset yielded radii of approximately 1,696 and 1,716~km, respectively, about 2.4\% and 1.2\% below the reference radius. Quality selection was associated with a reduction in radial RMS from approximately 38 to 24~km while retaining 5.08\% of the candidates. The fitted radii differed by approximately 19~km, indicating that point selection affected both radial scatter and the estimated global radius. In contrast, for anchor pair 11, selection moved the fitted radius farther from the reference, reinforcing that radius agreement alone does not establish reconstruction accuracy. The closer agreement of the 21-pair trusted-point radius with the reference must be interpreted in light of the geometric inputs used for reconstruction.\\
The time-separated datasets showed greater radial scatter.

For the single-site observations, the entire candidate cloud exhibited significant outliers in depth, and its estimated radius of approximately 3,835~km was more than double the reference value. The reconstruction based on a single location was therefore inaccurate. The outliers were predominantly distributed along the depth direction and extended over several thousand kilometers (Fig.~\ref{fig:reconstructions}e). The radius of the ``Trusted Points'' was approximately 1,758~km, which was just over 1\% above the reference value, although the radial RMS value remained at about 110~km. This consistency resulted from the point selection and is not proof of the reconstruction’s accuracy, since ``Trusted'' refers to acceptance based on the criteria of match quality and geometric consistency, and not to confirmation of the correctness of the assignment. Incorrect but internally consistent mappings can satisfy these criteria and may contribute to the remaining scatter. Both single-site images were acquired from the same location approximately 11 h apart. During this interval, Earth's rotation changed the observer's position in space, while lunar orbital motion and libration altered the viewing geometry. The resulting effective stereo geometry, together with correspondence uncertainties, may explain the large depth errors observed in Fig.~\ref{fig:reconstructions}e. Correspondence filtering reduced the gross outliers but could not fully compensate for these limitations.\\
For Apolda--Clifton Springs, even the trusted subset overestimated the radius by approximately 26\%, with a radial RMS of about 152~km. These examples show that radius agreement, radial scatter, point retention, and spatial coverage describe different aspects of reconstruction quality. A small radius difference alone does not establish accurate individual surface coordinates. Moreover, the quality criteria differ partly between the individual-pair and sequence branches, so their retention fractions should not be interpreted as success rates under identical tests.\newline
The parameter studies described in Methods characterize the sensitivity of the Boston--Santiago reconstruction to processing choices. The \(51 \times 51\)-pixel window was retained as the common working configuration for the three principal reconstructions, rather than identified as a unique optimum. In the updated sequence analysis, a \(31 \times 31\)-pixel window yielded the lowest trusted-point RMS and retained more trusted points than the \(51 \times 51\)-pixel window. A \(41 \times 41\)-pixel window yielded the lowest RMS for the complete candidate cloud. The \(51 \times 51\)-pixel setting returned the largest candidate count, illustrating that the preferred setting depends on the evaluation measure. The trusted-point radius rose slightly from the \(11 \times 11\) to the \(21 \times 21\)-pixel window, then decreased with each further window enlargement to \(91 \times 91\) pixels, while trusted-point retention fell from 959 to 161 across the full sweep. This systematic dependence could reflect the interaction between window support, spatially varying image structure, and point selection; the present results do not isolate its cause. These comparisons share the geometry and initial correspondence predictions established with the \(51 \times 51\)-pixel anchor search and should be interpreted within that common initialization.
Combining profiles from more pairs generally reduced the trusted-point RMS, with the full 21-pair sequence yielding the lowest value among the tested canonical subsets. The reduction was not strictly monotonic and accompanied a decrease in trusted-point count. The trusted-point radius also moved closer to the adopted reference. For the complete candidate clouds, however, increasing the pair count did not produce a corresponding general improvement in radial RMS or radius agreement. Because the accepted point sets changed, the lower trusted-point RMS cannot be attributed entirely to more accurate estimates at identical surface locations. The analysis therefore demonstrates the combined effects of profile fusion and quality selection within the tested sequence; it does not establish the benefit of adding observations beyond 21 pairs. \newline
The differences between the three single-pair configurations cannot be attributed to acquisition timing alone. Image quality, illumination, viewing geometry, and branch-specific acceptance criteria also differed. Nevertheless, the results illustrate the central challenges of terrestrial lunar stereophotogrammetry: small viewing angles amplify correspondence errors into depth errors, while atmospheric seeing, finite image resolution, resampling, and uncertain camera parameters complicate precise matching. Time-separated observations introduce additional changes in perspective and illumination. Sobel-based matching and geometric constraints help address these difficulties, but do not eliminate them.\\
The recovered shape must be interpreted in relation to the geometric information supplied to the reconstruction. For the Boston--Santiago sequence, the known lunar radius and measured image radii determine reference distances that contribute to the camera geometry, now computed within the Python workflow. Agreement of the fitted radius with the adopted lunar radius is therefore not an independent validation, and the observer-to-center distances are subject to the same limitation. In particular, the reference radius and measured angular radius jointly constrain the camera-to-center distances and thus the reconstruction scale; interpreting recovered curvature requires keeping this prior dependence explicit. Individual points are nevertheless recovered from image correspondences rather than projected onto a prescribed sphere, allowing departures from a spherical reconstruction to remain visible. The contribution is a reproducible demonstration of large-scale lunar shape recovery under explicit geometric assumptions. Its accuracy remains sensitive to correspondence errors, limb measurements, nominal camera calibration, and atmospheric image degradation.
Future improvements could combine dedicated calibration of the telescope--camera systems with coordinated observations. The calibration approach of Yan et al.~\cite{yan2020high}, which addresses limitations associated with target size, image blur, and depth of field, provides a potential starting point whose applicability to these telescope configurations would need to be tested. Calibration should characterize the camera parameters at the focus settings used for lunar imaging and account for subsequent image scaling and registration. Better constrained viewing rays could help reduce systematic geometric errors.\newline
A complementary experiment would record a complete lunar eclipse simultaneously from two widely separated sites, including entry into and exit from Earth's shadow. The moving shadow transition could provide temporal correspondence information in addition to surface texture, by analogy with the moving contrast edge used for event-based stereo measurements by Freitag et al.~\cite{freitag2025photometrically}. With conventional cameras, normalized intensity histories or transition times could be compared along geometrically constrained search paths. This would extend the present spatial matching approach to exploit naturally varying illumination. The broad, uncontrolled shadow transition, atmospheric variability, and reduced signal during totality may limit the benefit. Synchronized timing, documented exposure settings, and compensation for the changing viewing geometry would be essential. Any improvement in three-dimensional precision should be assessed against spatial-only matching using the same observations and evaluated surface locations.
Such improvements must also be considered in relation to the additional equipment and effort required. For the present approach, accessibility is part of the objective: documented inputs, open processing code, and inspectable outputs allow users to reproduce both the recovered curvature and the remaining deviations.\\
For practical lunar stereophotogrammetry, observations from widely separated sites should preferably be acquired nearly simultaneously, with accurate UTC timestamps and documented camera parameters. Using comparable imaging systems can simplify correspondence matching and geometric reconstruction. In the present dataset, NCC support windows between \(31 \times 31\) and \(51 \times 51\) pixels provided useful working configurations, although suitable window sizes depend on image scale and texture. Reconstruction quality should be assessed using both frontal and side views, since recognizable surface texture alone does not establish reliable depth information.
The resulting point clouds offer a practical connection between astronomical observation and photogrammetric measurement. Amateur astronomers can explore spatial information in familiar images, while photogrammetrists can investigate a demanding application of established methods. For readers drawn primarily by fascination with the Moon, the workflow makes the path from photograph to measurement visible and provides an opportunity to explore why that measurement succeeds in some respects and remains limited in others.

\section*{Methods}

\subsection*{Stereophotogrammetry with spatial correlation}

\begin{figure}[htbp]
\centering
\IfFileExists{fig_3.png}{\includegraphics[width=\linewidth,height=0.72\textheight,keepaspectratio]{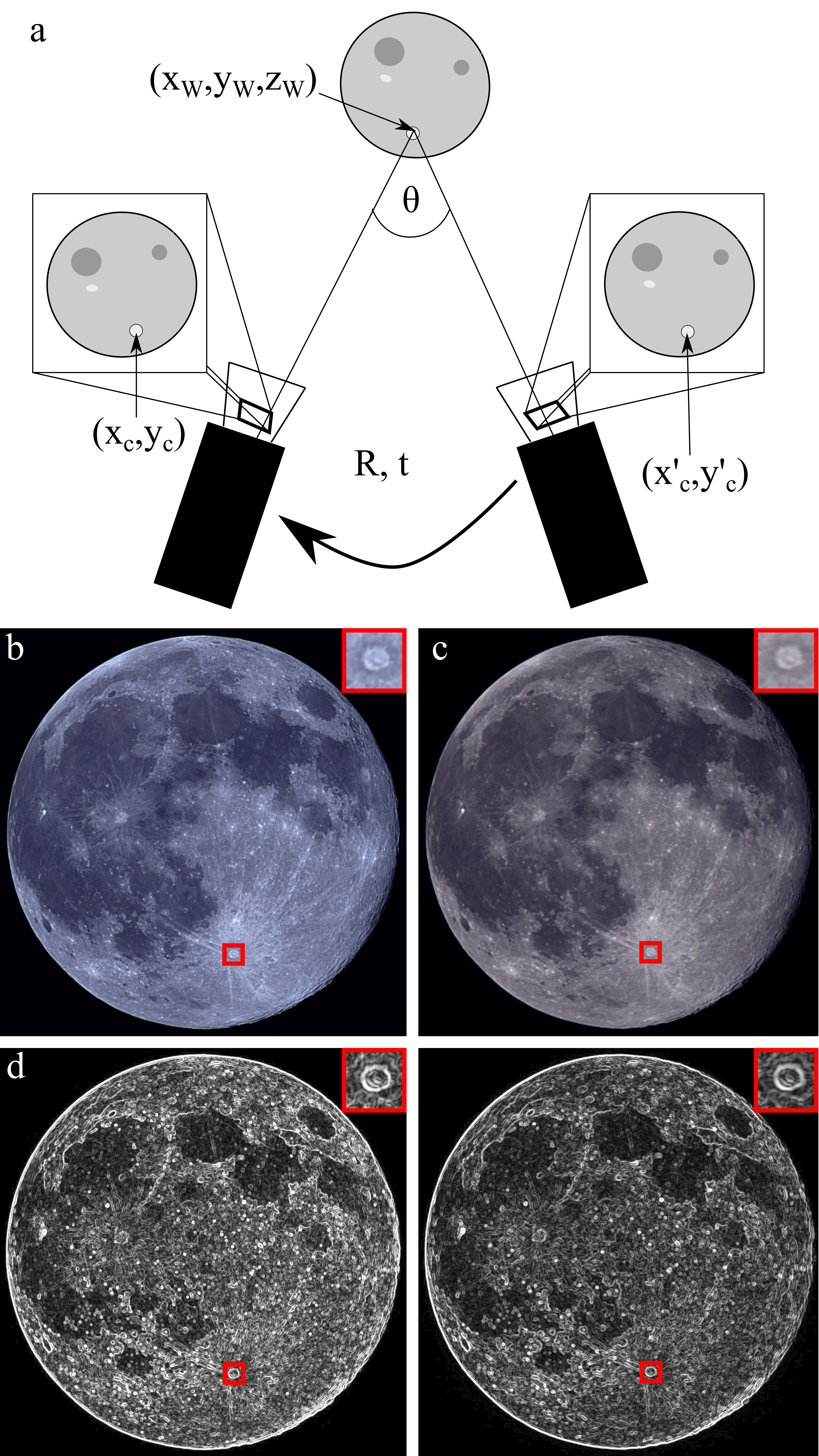}}{\fbox{\parbox[c][4cm][c]{0.9\linewidth}{\centering Figure 3: add \texttt{fig\_3.png}}}}
\caption{Stereophotogrammetry and spatial correlation. (a) Schematic measurement geometry. (b,c) Cropped and aligned intensity images from the Apolda observations, with a \(51 \times 51\)-pixel support window marked in red and enlarged in the upper right corner. (d,e) Gradient-magnitude representations of the same images with the corresponding window highlighted. Matching uses both signed Sobel components, rather than the displayed gradient magnitude.}
\label{fig:stereo_principle}
\end{figure}

Stereophotogrammetry is a well-established technique for measuring the three-dimensional shape of an object's surface. Two cameras observe the same surface from different viewing directions (Fig.~\ref{fig:stereo_principle}a). Suitable camera models include telecentric \cite{li2013accurate}, pinhole \cite{yan2020high,zhang2000flexible}, and ray-based models \cite{grossberg2001general}. The pinhole model is used here. For a homogeneous world coordinate \(\tilde{\mathbf X}=(X,Y,Z,1)^T\) and image coordinate \(\tilde{\mathbf x}_i=(u_i,v_i,1)^T\), the imaging process is described by
\begin{equation}
\lambda_i\tilde{\mathbf x}_i=K_i[R_i\mid\mathbf t_i]\tilde{\mathbf X},
\qquad
K_i=\begin{pmatrix}f_{x,i}&s_i&m_{x,i}\\0&f_{y,i}&m_{y,i}\\0&0&1\end{pmatrix}.
\end{equation}
The camera matrix contains focal lengths in pixel units, the principal-point coordinates, and skew. Here the skew is set to zero. The rotation \(R_i\) maps the reconstruction frame into camera coordinates, and \(\mathbf t_i=-R_i\mathbf C_i\), where \(\mathbf C_i\) is the camera center. These parameters are generally obtained by calibration \cite{yan2020high,li2013accurate,zhang2000flexible,grossberg2001general}. In the present study, nominal camera parameters and documented image transformations were used; a dedicated experimental calibration of the telescope--camera systems was not performed.

The camera models assign a viewing ray to each image location. When the relative camera geometry is known \cite{hartley1997defense}, corresponding locations provide rays from which an object point can be triangulated. Epipolar geometry reduces correspondence search to a line in the other image; rectification can further simplify this search.\newline
Structured illumination \cite{zuo2018phase}, imaging outside the visible spectrum \cite{gentsch2026uv,landmann20203d}, and event cameras \cite{freitag2025photometrically,freitag2024advancing} address different demanding measurement situations. Where structured illumination is not feasible but surface features are sufficiently distinct, spatial correlation provides a means of identifying correspondences by comparing a pixel neighborhood between views.
Gradient-based representations can emphasize local structure and reduce sensitivity to slowly varying brightness differences \cite{hirschmuller2008evaluation}. Figure~\ref{fig:stereo_principle}b--e illustrates the intensity images and their Sobel representation. For the implemented Sobel-vector NCC, horizontal and vertical gradient samples from each support window are concatenated into vectors \(\mathbf a\) and \(\mathbf b\). Their normalized cross-correlation is
\begin{equation}
\rho=\frac{\sum_j(a_j-\bar a)(b_j-\bar b)}{\sqrt{\sum_j(a_j-\bar a)^2\sum_j(b_j-\bar b)^2}}.
\end{equation}
The NCC coefficient ranges from \(-1\) to \(1\). Larger positive values indicate stronger agreement between the compared gradient patterns. Correlation strength and the separation between competing peaks provide indicators of correspondence quality, but neither establishes correctness on its own. The reconstruction therefore combines matching criteria with consistency checks. The single-pair and sequence branches use partly different acceptance criteria, as specified below.

Depth sensitivity depends on the angle \(\theta\) between viewing rays and the uncertainty \(\delta x_C\) in locating corresponding features. A simplified local estimate is
\begin{equation}
\delta z\approx\frac{\delta x_C}{\beta\sin\theta},
\end{equation}
where \(\delta x_C\) is expressed in pixels and \(\beta\) is the local image scale in pixels per unit object length. This relation illustrates the amplification of correspondence uncertainty at small viewing angles; it is not a complete uncertainty model for the present reconstructions \cite{luhmann2023close,hausler2011limitations}.

\subsection*{Obtaining stereo views from one observing site: Earth's rotation and lunar libration}

\begin{figure}[htbp]
\centering
\IfFileExists{fig_4.png}{\includegraphics[width=\linewidth,height=0.72\textheight,keepaspectratio]{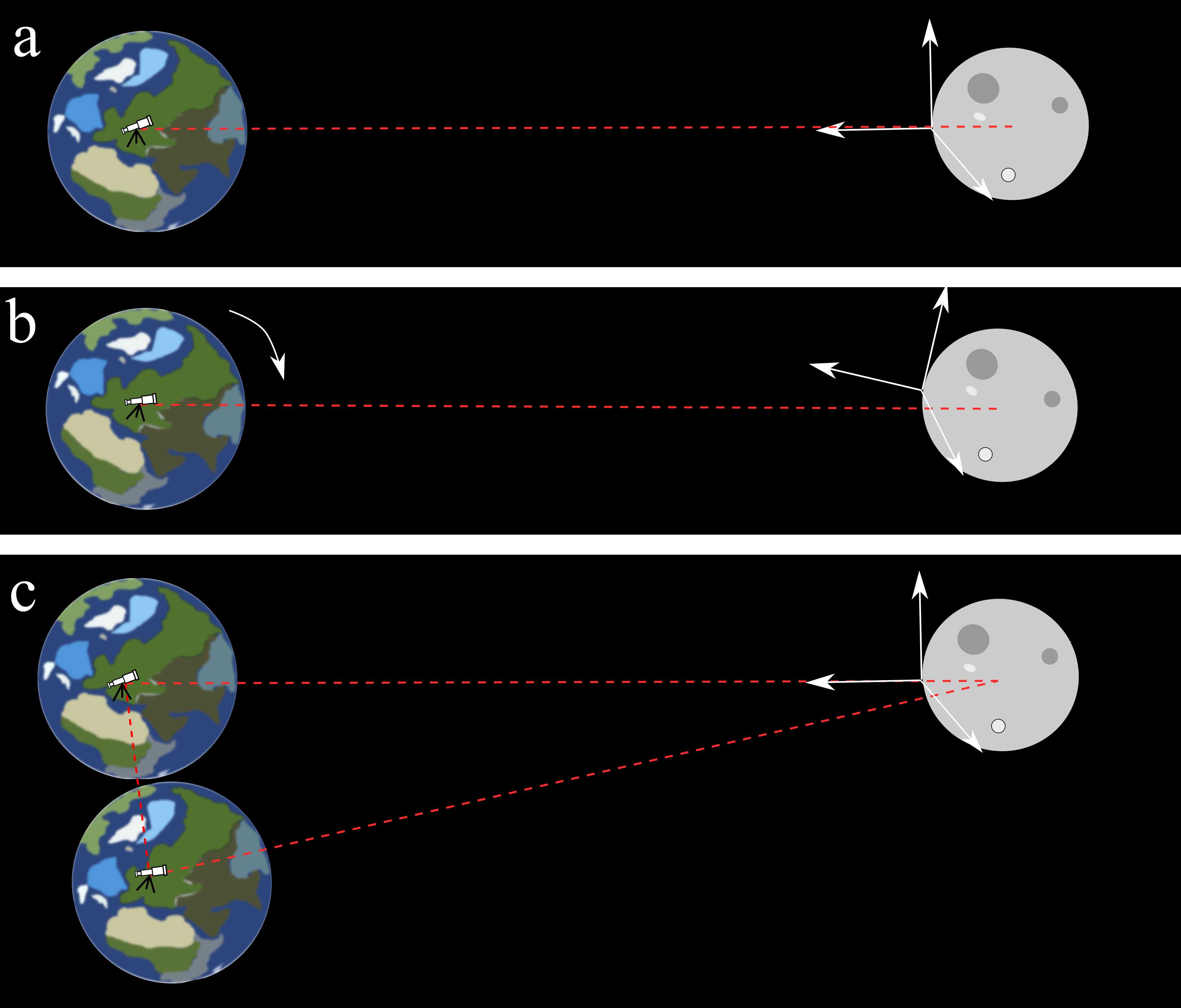}}{\fbox{\parbox[c][4cm][c]{0.9\linewidth}{\centering Figure 4: add \texttt{fig\_4.png}}}}
\caption{Stereo viewing geometry from one terrestrial observing site at different times. (a,b) Earth rotation and the changing lunar position and orientation alter the viewing direction between acquisition times \(t_1\) and \(t_2\). (c) Expressing both observations in a common Moon-fixed reference frame yields two effective observer positions and a stereo baseline. Distances, sizes, and angular changes are not to scale.}
\label{fig:single_site_geometry}
\end{figure}

Two views suitable for stereo reconstruction can be acquired from the same terrestrial observing site at different times (see Fig. \ref{fig:single_site_geometry}). Although the telescope remains at a fixed geographic location, Earth's rotation changes the observer's position in space. At the same time, the Moon moves along its orbit and its orientation relative to the observer changes. The two images can therefore provide different viewing directions toward the same lunar surface features. Lunar libration describes changes in the visible aspect of the Moon \cite{eckhardt1981theory,folkner2014planetary}. Much of the apparent libration arises from the geometry of the Moon's orbit and rotation, while physical libration represents smaller variations in its actual rotational motion. An additional perspective change arises because the observer is located on the surface of the rotating Earth rather than at its center. This contribution is commonly termed diurnal libration. For observations separated by several hours, the observer's motion due to Earth's rotation must therefore be included alongside the changing lunar position and orientation.
For reconstruction, both observations are expressed in a common reference frame fixed to the Moon. In this frame, the same terrestrial site occupies two different observer positions at the acquisition times, forming an effective stereo baseline. Ephemeris-derived positions and orientations are used to describe this geometry. The baseline is consequently determined by the combined observer--Moon geometry, rather than by geographic site separation alone. This allows the evening and morning observations used here, acquired approximately ten hours apart, to be treated as a stereo pair.\newline
A larger difference in viewing direction can improve depth sensitivity if correspondence accuracy is maintained. However, increasing the time separation also changes illumination, shadows, and the appearance of surface features. Selecting observations therefore requires a compromise between useful stereo geometry and sufficiently similar image content. The largest libration difference does not necessarily provide the most suitable image pair for spatial correlation.

\subsection*{Observational datasets and acquisition configurations}

Three datasets were used to examine practical configurations for terrestrial lunar stereophotogrammetry: observations from different sites at different times, observations from one site at different times, and nearly simultaneous observations from two sites. Representative images are shown in Fig.~\ref{fig:observations}. The datasets differ in image quality, illumination, acquisition conditions, and the number of available observations. They therefore constitute complementary case studies rather than a controlled comparison of individual acquisition parameters.
The first dataset comprises images acquired in Apolda, Germany, and Clifton Springs, Australia, on January 14, 2025. The reported local acquisition times were converted to 05:02 UTC and 11:06 UTC, respectively, giving a separation of 6 h 04 min. The adopted observing coordinates were approximately 11.514\(^{\circ}\) E, 51.025\(^{\circ}\) N for Apolda and 144.567\(^{\circ}\) E, 38.150\(^{\circ}\) S for Clifton Springs, with assumed elevations of 200 m and 20 m. These values represent approximate observing locations rather than surveyed telescope positions.
The second dataset consists of an evening and a morning observation from the same site in Apolda on November 5--6, 2025. The processing timestamps were 19:44:30 UTC and 06:06:30 UTC, corresponding to a separation of 10 h 22 min. These timestamps specify the values used in the reconstruction and do not imply independently verified timing accuracy at the second level. The same Apolda coordinates were used for both observations. Location labels embedded in the image exports were superseded by the confirmed acquisition location in Apolda.\newline
The third dataset comprises video recordings of the March 3, 2026, lunar eclipse from Boston, USA, and Santiago, Chile, recorded for the artwork \textit{Earth is the Oldest Stereoscope} \cite{zhao_stereoscope}. Frames were paired using the UTC mapping supplied with the recordings. A fixed selection of 21 image pairs was used for the principal sequence reconstruction. We describe these pairs as nearly simultaneous because discrete frame selection and uncertainty in the acquisition-time mapping prevent a claim of exact synchronization. The predefined frame selection was retained in the revised Python workflow. Within this sequence, pair 11 served as the anchor for constructing the viewing geometry and establishing the initial correspondence predictions. The geometry was computed within the workflow rather than imported as an externally determined camera configuration. The selected frame indices and the timing information adopted for pairing are documented with the accompanying dataset \cite{moon_stereo_data_code}. The designation ``nearly simultaneous'' refers to this adopted pairing and does not imply independently verified synchronization of the recordings.

\begin{table}[htbp]
\centering
\caption{Observational datasets and adopted acquisition metadata.}
\label{tab:acquisition_metadata}
\begingroup
\small
\setlength{\tabcolsep}{2pt}
\renewcommand{\arraystretch}{1.2}
\begin{tabular}{@{}>{\raggedright\arraybackslash}p{0.07\linewidth}>{\raggedright\arraybackslash}p{0.22\linewidth}>{\raggedright\arraybackslash}p{0.15\linewidth}>{\raggedright\arraybackslash}p{0.26\linewidth}>{\raggedright\arraybackslash}p{0.20\linewidth}@{}}
\toprule
\textbf{Config.} & \textbf{Acquisition date and time (UTC)} & \textbf{Temporal separation} & \textbf{Adopted site coordinates (longitude, latitude)} & \textbf{Adopted elevation} \\
\midrule
1 & January 14, 2025: 05:02 and 11:06 & 6 h 04 min & Apolda: 11.5139\(^{\circ}\) E, 51.0247\(^{\circ}\) N; Clifton Springs: 144.5667\(^{\circ}\) E, 38.1500\(^{\circ}\) S & Apolda: 200 m; Clifton Springs: 20 m \\
2 & November 5, 2025: 19:44:30; November 6, 2025: 06:06:30 & 10 h 22 min & Apolda: 11.5139\(^{\circ}\) E, 51.0247\(^{\circ}\) N for both observations & 200 m for both observations \\
3 & March 3, 2026; selected frames and timing metadata documented with the dataset & Nearly simultaneous within each pair & Boston: 71.06\(^{\circ}\) W, 42.36\(^{\circ}\) N; Santiago: 70.66\(^{\circ}\) W, 33.45\(^{\circ}\) S & No separate elevations; sites represented on a spherical Earth of radius 6,371 km \\
\bottomrule
\end{tabular}
\par\medskip
\begin{minipage}{\linewidth}\footnotesize
Coordinates and elevations are adopted processing inputs rather than surveyed telescope positions. The Apolda and Clifton Springs elevations are assumed values. Listed timestamps reproduce the acquisition times adopted for processing and do not establish timing accuracy at the displayed precision. For the time-separated datasets, the observing locations and times were combined with ephemeris information to establish the viewing geometry. For the Boston--Santiago sequence, the Python workflow computed the site baseline and constructed the relative camera geometry using nominal camera parameters, measured lunar image radii, and the adopted lunar radius of 1,737.4 km. Image pair 11 served as the anchor. The resulting geometry was held fixed throughout the parameter comparisons, and its inputs and derived quantities were recorded in the geometry provenance file.
\end{minipage}
\endgroup
\end{table}

The analysis used the supplied telescope image products and decoded video frames. Stacking, sharpening, compression, and other processing performed before the data were provided are therefore part of the input characteristics. Known image dimensions and export transformations were retained when defining the camera models. Image preparation performed within the reconstruction workflow is described in the following sections. All three configurations were evaluated using a \(51 \times 51\)-pixel Sobel-vector NCC support window as a common working configuration. For the Boston--Santiago sequence, additional analyses varied the support-window size and the number of contributing pairs. Both parameter sweeps shared the geometry derived from anchor pair 11 and the initial correspondence predictions established using the \(51 \times 51\)-pixel anchor analysis. They therefore assess sensitivity to processing choices within a common initialization rather than independent reconstructions with separately estimated geometry.

\subsection*{Defining the viewing geometry from camera parameters and ephemerides}

The camera model introduced above connects image coordinates to viewing directions. Applying this model to the lunar observations requires intrinsic parameters for the processed images and a geometric description of the cameras relative to the Moon. These inputs determine the viewing rays used for triangulation and the geometric predictions used to guide correspondence search. For the Seestar S50 image pairs, nominal values of 250 mm for the focal length and 2.9 \(\mu\mathrm{m}\) for the detector pixel pitch were used. Boston and Santiago used the same Seestar S50 model, and identical nominal optical and detector values were assigned to both cameras; these values were not obtained from a separate calibration of either instrument. The corresponding focal length in pixel units was calculated as

\begin{equation}
f_{x,i}=\frac{1000 f_i}{p_i}s_{x,i}
\end{equation}

\begin{equation}
f_{y,i}=\frac{1000 f_i}{p_i}s_{y,i}
\end{equation}

where (\(f_i\)) is the focal length in millimeters, (\(p_i\)) is the pixel pitch in micrometers, and \(s_{x,i}\) and \(s_{y,i}\)  describe resizing relative to the native detector image. These device specifications define a nominal camera model rather than an independent calibration of the complete acquisition and export process \cite{yan2020high,li2013accurate,zhang2000flexible,grossberg2001general}. Cropping changes the principal-point coordinates but does not by itself change the focal length in pixels. The implementation uses effective principal-point coordinates associated with the prepared, Moon-centered images. The intrinsic parameters and coordinate transformations adopted for each dataset are retained in the processing configuration.

For the two time-separated datasets, the camera positions and orientations were expressed in a common Moon-fixed reference frame. Ephemeris information from JPL Horizons \cite{jpl_horizons} was combined with the adopted acquisition times and observing locations in Table \ref{tab:acquisition_metadata} to describe the observer--Moon geometry at each epoch. This accounts for the changing relationship between the terrestrial observing sites and the lunar surface. The effective baseline was calculated from the two observer positions in this common frame; it is therefore not simply the geographic distance between the observing sites.\newline
For the Boston--Santiago sequence, the viewing geometry was computed within the Python workflow using image pair 11 as the reference pair. The baseline was calculated as the straight-line chord between the sites on a spherical Earth with a radius of 6,371 km; separate observer heights were not included. The distance from each camera to the lunar center was estimated from the measured lunar image radius and the adopted physical lunar radius of 1,737.4 km. Specifically, for an image radius \(r_{\mathrm{px}}\) and focal length \(f_{\mathrm{px}}\), the reference distance was calculated as \(D=R_{\mathrm{Moon}}\frac{\sqrt{f_{\mathrm{px}}^2+r_{\mathrm{px}}^2}}{r_{\mathrm{px}}}\). The two reference distances and the baseline defined a triangle from which the relative camera rotation and translation were constructed in the centered camera frames. Lunar image radii were measured in the prepared anchor images by thresholding the grayscale intensity at 45 on an 8-bit scale and retaining the largest eight-connected component. Boundary samples were obtained from the first and last occupied pixels in each image row and column. A circle was fitted to these samples using iteratively reweighted algebraic least squares with Tukey weights, with up to 15 iterations. The resulting image radii and the adopted physical lunar radius were used to estimate the camera-to-center reference distances. Following the image-based bootstrap correction, the right-image radius was measured again and the triangle geometry was updated. The resulting rotation and translation were then held fixed throughout the kernel-size and pair-count comparisons. No additional core-based attitude refinement was applied in this sequence branch.

As a plausibility check of the distance scale, the observer-to-lunar-center distances inferred from the apparent lunar radii were compared with independent geometric topocentric ranges from JPL Horizons \cite{jpl_horizons} for March 3, 2026, at 05:00 UTC (anchor pair 11). The Horizons values were 376,304.5~km for Boston and 376,808.8~km for Santiago, using the approximate site coordinates in Table~\ref{tab:acquisition_metadata} and an assumed elevation of 0~km at both sites. The corresponding distances from the nominal camera model were 374,091.9~km and 374,146.6~km, respectively, i.e., shorter by 2,212.6~km (0.59\%) and 2,662.3~km (0.71\%). While the absolute distance scale thus agreed within 1\%, the difference between the two observer ranges was less accurately reproduced (54.7~km in the model versus 504.3~km in Horizons). The approximately 450-km discrepancy in this range difference corresponds to a difference of roughly 0.5~pixels in the relative lunar image radii at the adopted image scale, illustrating sensitivity to limb localization. Uncertainty in the nominal focal length may also contribute to the absolute range deviations. This comparison provides a plausibility check of the adopted distance scale, not an independent validation of the reconstructed lunar surface.

Let \(\mathbf C_i\) denote the camera center in the common reconstruction frame and let \(R_i\) transform directions from that frame into camera coordinates. For a homogeneous image coordinate \(\tilde{\mathbf x}_i=(u_i,v_i,1)^T\), the associated unit viewing direction is

\begin{equation}
\mathbf d_i=\frac{R_i^T K_i^{-1}\tilde{\mathbf x}_i}{\left\|R_i^T K_i^{-1}\tilde{\mathbf x}_i\right\|}
\end{equation}

The viewing ray is then \(\mathbf C_i+\lambda_i\mathbf d_i\), where \(\lambda_i>0\) is the distance along the ray. Corresponding image locations provide the two rays used for triangulation. Rotations, translations, cropping, and other image-coordinate transformations introduced during preparation must remain consistent with this ray construction. The supplied geometry includes reference-range information used in geometric prediction. Reconstructed coordinates and observer-to-center distances consequently depend on these inputs as well as on the measured image correspondences. Agreement with a reference range used to establish the geometry is therefore a consistency result rather than an independent determination of the Earth--Moon distance.
No prescribed sphere or elevation model was imposed as the surface to be recovered during triangulation. For the Boston--Santiago sequence, however, the adopted lunar radius entered the preceding construction of the viewing geometry through the limb-derived reference distances. After reconstruction, a sphere with a free center and radius was fitted to each evaluated point set. Comparison with the adopted radius therefore characterizes the resulting reconstruction conditional on this geometric input rather than providing an independent measurement of lunar size. The sphere-fitting procedure and residual measures are described below.

\subsection*{Preparing lunar images for gradient-based correspondence matching}

Image preparation establishes a consistent representation for comparing corresponding lunar features. The supplied images were oriented according to the adopted processing configuration, and the lunar disk was identified to define the region used for correspondence search. Image borders, annotations, and the surrounding background were excluded from the sampling region. Candidate locations were further restricted to positions for which the required correlation support could be evaluated. These image-domain restrictions define where matching is attempted; they do not impose a three-dimensional surface.
Geometric transformations applied during preparation were recorded and accounted for in the camera model or the mapping of image coordinates. This is necessary because rotating, translating, or resizing an image changes the relationship between its pixel coordinates and the associated viewing rays. Residual alignment between the two views was addressed separately by the bootstrap procedure described below. The prepared images were converted to grayscale and smoothed with a Gaussian filter with a standard deviation of 0.8 pixels. Horizontal and vertical intensity gradients, \(G_x\) and \(G_y\), were then calculated using the \(3 \times 3\) Sobel operators. This representation emphasizes local intensity transitions associated with lunar surface features and reduces the influence of slowly varying brightness differences. It does not remove changes caused by shadows, atmospheric seeing, or differences in image sharpness.
Both signed gradient components were retained for correspondence matching. For each correlation window, the samples from \(G_x\) and \(G_y\) were concatenated into a single vector, preserving information about the direction and strength of local intensity changes. The resulting vectors were compared using normalized cross-correlation, as detailed in the correspondence-search subsection.

For illustration, Fig.~\ref{fig:stereo_principle}d, e display the gradient magnitude,
\begin{equation}
G_{\mathrm{mag}}=\sqrt{G_x^2+G_y^2}
\end{equation}
which provides an intuitive view of the structures emphasized by the Sobel representation. Display scaling was used only for visualization; matching used the numerical signed gradient components. The \(3 \times 3\) derivative operators should be distinguished from the \(51 \times 51\)-pixel NCC support window used for the principal reconstructions. The former estimates local intensity gradients, whereas the latter determines the image neighborhood contributing to each correspondence comparison.

\subsection*{Aligning the images and locating corresponding surface features}

The viewing geometry established as described above provides an initial prediction of the correspondence between the two images. Residual differences in image orientation and position can nevertheless displace corresponding features from their predicted locations. An image-based bootstrap was therefore used to estimate residual alignment before the final correspondence search. Where a previously determined bootstrap transformation was retained in the processing configuration, that transformation was applied directly.
The bootstrap evaluated Sobel-vector NCC over a sparse set of image locations using a two-dimensional search around the initial predictions. Correspondences passing the bootstrap acceptance criteria were used to estimate a residual in-plane rotation and translation. The resulting alignment was assessed through the remaining distances of the matched points from their predicted epipolar lines. The applied transformation was retained for consistent mapping between the prepared images and the viewing geometry. For the Boston--Santiago sequence, the bootstrap transformation was estimated from anchor pair 11 and subsequently applied to the prepared right images throughout the sequence. The right-image limb radius and triangle geometry were updated after this anchor correction, as described above; the bootstrap was not re-estimated separately for each parameter setting.
For the two time-separated single-pair reconstructions, refinement of the relative camera orientation followed the initial alignment. This step used provisional correspondences from a central region of the lunar disk, referred to as the core region. Restricting the refinement to this region reduces the influence of the strongly foreshortened limb and of neighborhoods that intersect the disk boundary. The refinement used image correspondences and geometric consistency; agreement with a fitted sphere was not an optimization objective. The enabled refinement settings and resulting orientation corrections were recorded for each reconstruction.\newline
The final correspondence search evaluated a regular grid of source-image locations within the usable lunar region. For each location, the camera geometry defined an epipolar search direction in the second image. Sobel-vector NCC was evaluated over candidate displacements using a \(51 \times 51\)-pixel support window, producing a correlation profile that describes the agreement between the source neighborhood and successive target neighborhoods. The selected peak provided the candidate displacement, with subpixel refinement used to estimate its position between sampled shifts. Peak height alone was not treated as sufficient evidence of a reliable correspondence. Additional diagnostics assessed the distinction from competing peaks and whether the selected maximum lay near a search boundary. These measures identify potentially ambiguous or insufficiently constrained matches. The search intervals, sampling increments, and acceptance thresholds are specified in the accompanying processing configurations. Their use in distinguishing the complete candidate cloud from the trusted subset is described below. For individual image pairs, the selected correspondences were passed to triangulation. 

\subsection*{Combining correspondence evidence from multiple image pairs}

For the Boston--Santiago sequence, correspondence evidence was combined across the selected image pairs before the final displacement was determined. Each pair contributed a Sobel-vector NCC profile for a given source-image location. Combining these profiles allows information from repeated observations to contribute to a common correspondence estimate while retaining the displacement dependence of the matching evidence.

The prepared images were registered to a common image grid. An anchor pair provided the initial correspondence predictions, and the remaining pairs were evaluated within local displacement intervals around these predictions. Residual pair-dependent shifts were estimated and used to align the correspondence profiles before fusion. This alignment is necessary because a small registration offset would otherwise cause profiles from different pairs to support different displacement values even when they describe the same surface feature. For each grid location, the aligned NCC profiles were transformed using the Fisher transformation\cite{fisher1921probable},
\begin{equation}
z_j(d)=\operatorname{atanh}\!\left(\rho_j(d)\right)
\end{equation}
where \(\rho_j(d)\) is the correlation coefficient for pair \(j\) at displacement \(d\). Correlation values were clipped within the open interval \((-1,1)\) to avoid numerical singularities. The transformed profiles were combined using the median across valid contributing pairs at each displacement. This produces a robust aggregate profile and limits the influence of individual observations with atypical correlation values. The final displacement was selected from the fused profile and refined at subpixel level. Correspondence-quality diagnostics were then used to assess the selected peak before triangulation and point classification. Thus, the sequence reconstruction combines image-based matching evidence rather than averaging independently reconstructed three-dimensional points. No agreement with a reference sphere or lunar elevation model was used as a criterion for selecting the fused displacement. The principal sequence reconstruction used all 21 selected pairs. The pair-count analysis applied the same procedure to subsets containing 1, 5, 9, 13, 17, and 21 pairs. These subsets shared the common registration and geometric information established for the sequence. In particular, the single-pair result for anchor pair 11 uses the same sequence-level initialization and correspondence predictions as the multi-pair results, but only its own NCC profile contributes to the final correspondence estimate. Consequently, the pair-count analysis measures the effect of the number of profiles contributing to fusion, rather than the performance of fully independent reconstructions requiring only the stated number of input pairs.

\subsection*{Reconstructing three-dimensional points and assessing correspondence quality}

The selected image correspondences were converted into three-dimensional coordinates using the camera models and viewing geometry described above. Each correspondence defines two viewing rays in the common reconstruction frame. Because measurement errors generally prevent these rays from intersecting exactly, triangulation estimates a point from their closest approach. The resulting coordinates retain the metric scale supplied by the camera geometry and observer positions. No spherical surface constraint was applied during this step. Two point sets were retained for evaluation. The complete candidate cloud contains correspondences for which the processing returned a finite reconstruction satisfying the candidate-output criteria. The trusted subset additionally satisfies the specified matching-quality and geometric-consistency criteria. Candidate acceptance therefore indicates that a reconstruction could be computed, whereas trusted acceptance indicates stronger support under the applied tests. Neither designation independently establishes the correctness of a correspondence.
Matching-quality assessment considered the NCC peak value, its distinction from competing peaks, and its position within the search interval. A maximum near a search boundary can indicate that the correct displacement lies outside the evaluated interval, while similar competing peaks indicate ambiguity. Where enabled, reverse consistency was assessed by searching from the matched location in the second image back toward the first image and comparing the recovered position with the original source location. Geometric checks assessed whether the associated rays supported an admissible reconstruction. The enabled tests and their thresholds were retained in the processing configurations. In particular, reverse-consistency testing in the individual-pair reconstructions should be distinguished from the sequence branch, where this test was skipped. For the sequence, correspondence acceptance was based on the fused matching evidence and the applicable geometric criteria. The trusted subsets therefore represent acceptance under the documented criteria for each processing branch, rather than identical tests across all three acquisition configurations. Distance from a fitted sphere was not used to define these subsets.
Candidate completeness was calculated as the number of candidate points divided by the number of evaluated source-grid locations. The trusted-point fraction was calculated relative to the candidate cloud. These measures describe output availability and retention, respectively; neither is a measure of correctly reconstructed surface area. Spatial coverage was inspected separately because accepted points may be concentrated in particular regions of the lunar disk. Both point sets were exported for quantitative evaluation and visualization. Point colors were sampled from the corresponding source-image locations, preserving a visual connection to the original observations. These values encode image appearance rather than height or matching confidence. The reconstructed coordinates were subsequently evaluated by fitting a sphere separately to each point set, as described in the following subsection.

\subsection*{Evaluating global shape and sensitivity to processing choices}

The global shape was evaluated by fitting a sphere with a free center and radius separately to each complete candidate cloud and its trusted subset. The same iteratively reweighted algebraic least-squares estimator was applied throughout. The fit was initialized with equal weights, followed by residual-dependent reweighting to reduce the influence of large deviations. The fitted sphere was used only for evaluation and did not modify the reconstructed coordinates or the previously defined point sets.\newline
For a reconstructed point \(\mathbf X_k\), the signed radial residual was calculated as 

\begin{equation}
r_k=\|\mathbf X_k-\mathbf c\|-R_c
\end{equation}

where \(\mathbf c\) and \(R_c\) are the fitted sphere center and radius. Radial RMS was then calculated without fitting weights over all \(N\) points in the evaluated set,

\begin{equation}
\mathrm{RMS}=\sqrt{\frac{1}{N}\sum_{k=1}^{N}r_k^2}
\end{equation}

\begin{figure}[htbp]
\centering
\IfFileExists{fig_5.png}{\includegraphics[width=\linewidth,height=0.72\textheight,keepaspectratio]{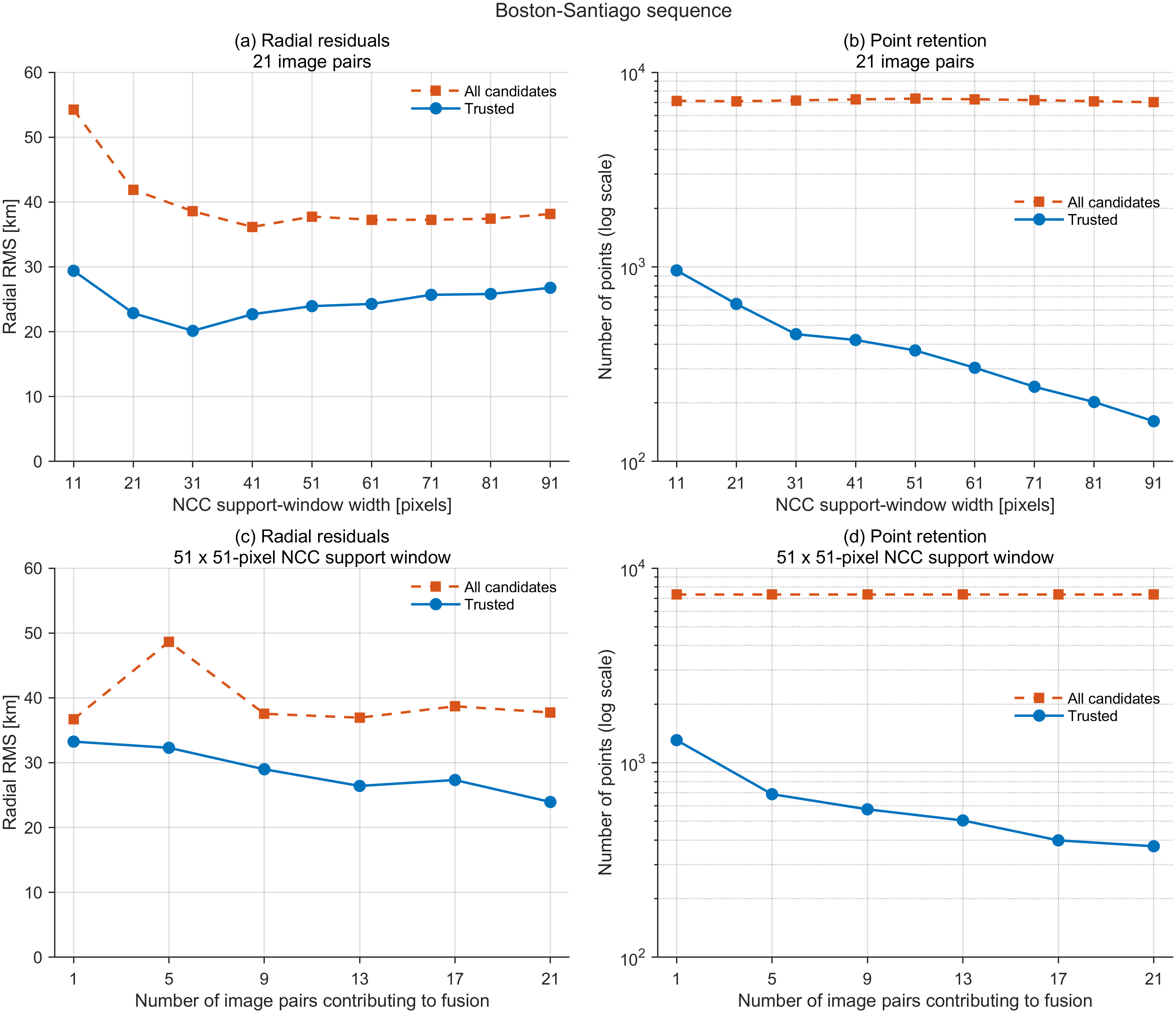}}{\fbox{\parbox[c][4cm][c]{0.9\linewidth}{\centering Figure 5: add \texttt{fig\_5.png}}}}
\caption{Sensitivity of the Boston--Santiago reconstruction to NCC support-window size and contributing pair count. (a,b) Radial RMS and point count versus support-window width for 21 pairs. (c,d) Corresponding measures versus pair count for a \(51 \times 51\)-pixel window. Orange squares: all candidates; blue circles: trusted points. Point-count axes are logarithmic. Radial RMS refers to a separately fitted sphere for each point set. Curves show designated canonical reconstructions, not averages over repeated selections; lines serve as visual guides. All settings share geometry and anchor information, while accepted point sets may differ. Numerical results appear in Tables~\ref{tab:kernel_sweep} and~\ref{tab:pair_count_sweep}.}
\label{fig:parameter_sweeps}
\end{figure}

For the Boston--Santiago sequence, the reference radius also entered the construction of the viewing geometry. The signed radius difference therefore describes agreement with an adopted geometric input and is not an independent accuracy assessment. The 95th percentile of \(|r_k|\) was reported as an additional measure of the residual distribution. The signed radius difference was defined as \(\Delta R=R_c-R_{\mathrm{ref}}\), using a reference radius of \(R_{\mathrm{ref}}=1{,}737.4\) km. Radius difference and radial residuals quantify different properties: the former describes agreement with the reference size, whereas the latter describes agreement with the separately fitted sphere. Neither directly establishes local topographic accuracy. Distances from the modeled observer positions to the fitted center were calculated as \(D_i=\|\mathbf c-\mathbf C_i\|\), with both positions expressed in the same reconstruction frame. These distances were treated as outputs conditional on the supplied geometry. Quantitative comparisons used the common evaluation script; CloudCompare was used for point-cloud visualization in Fig.~\ref{fig:reconstructions}.
Two sensitivity analyses were performed for the Boston--Santiago sequence. First, the square NCC support-window width was varied from 11 to 91 pixels in increments of 10 pixels while retaining all 21 image pairs (Table~\ref{tab:kernel_sweep}, Figure~\ref{fig:parameter_sweeps}). The \(3 \times 3\) Sobel derivative operators were unchanged. Second, the support window was fixed at \(51 \times 51\) pixels and the number of profiles contributing to fusion was varied using the designated subsets of 1, 5, 9, 13, 17, and 21 pairs (Table~\ref{tab:pair_count_sweep}). The tables report the evaluated reconstruction for each designated setting rather than averages over repeated subset selections.
The pair-count reconstructions shared the sequence registration and reference geometry, and therefore do not represent independent processing experiments using only the stated number of input pairs. Point acceptance was evaluated separately for each setting, so both the number and spatial distribution of retained points could change. RMS differences consequently reflect changes in correspondence estimates and point selection. Point counts, radius differences, and radial residuals were therefore considered together when assessing sensitivity. The \(51 \times 51\)-pixel window was retained as the common working setting for the three principal reconstructions.

\begin{table}[htbp]
\centering
\caption{Sensitivity to NCC support-window size for the 21-pair Boston--Santiago sequence.}
\label{tab:kernel_sweep}
\begingroup
\small
\setlength{\tabcolsep}{2pt}
\renewcommand{\arraystretch}{1.2}
\begin{tabular}{@{}llrrrrr@{}}
\toprule
NCC window & Point set & Points & \shortstack{Radius\\(km)} & \shortstack{Signed radius\\difference (km)} & \shortstack{Radial RMS\\(km)} & \shortstack{95th-percentile\\absolute residual (km)} \\
\midrule
\(11 \times 11\) & All candidates & 7,139 & 1,694.1 & $-$43.3 & 54.2 & 108.3 \\
\(11 \times 11\) & Trusted & 959 & 1,748.1 & +10.7 & 29.4 & 60.7 \\
\(21 \times 21\) & All candidates & 7,099 & 1,714.3 & $-$23.1 & 41.9 & 84.4 \\
\(21 \times 21\) & Trusted & 645 & 1,753.4 & +16.0 & 22.9 & 46.5 \\
\(31 \times 31\) & All candidates & 7,174 & 1,710.1 & $-$27.3 & 38.6 & 77.3 \\
\(31 \times 31\) & Trusted & 451 & 1,743.7 & +6.3 & 20.1 & 38.3 \\
\(41 \times 41\) & All candidates & 7,255 & 1,707.4 & $-$30.0 & 36.2 & 70.3 \\
\(41 \times 41\) & Trusted & 421 & 1,731.7 & $-$5.7 & 22.7 & 43.2 \\
\(51 \times 51\) & All candidates & 7,319 & 1,696.5 & $-$40.9 & 37.7 & 74.1 \\
\(51 \times 51\) & Trusted & 372 & 1,715.9 & $-$21.5 & 23.9 & 45.7 \\
\(61 \times 61\) & All candidates & 7,269 & 1,691.3 & $-$46.1 & 37.3 & 75.0 \\
\(61 \times 61\) & Trusted & 303 & 1,707.2 & $-$30.2 & 24.3 & 50.6 \\
\(71 \times 71\) & All candidates & 7,197 & 1,687.7 & $-$49.7 & 37.3 & 75.9 \\
\(71 \times 71\) & Trusted & 242 & 1,689.7 & $-$47.7 & 25.7 & 53.0 \\
\(81 \times 81\) & All candidates & 7,104 & 1,684.1 & $-$53.3 & 37.4 & 75.5 \\
\(81 \times 81\) & Trusted & 202 & 1,685.2 & $-$52.2 & 25.8 & 45.7 \\
\(91 \times 91\) & All candidates & 7,017 & 1,681.7 & $-$55.7 & 38.1 & 77.9 \\
\(91 \times 91\) & Trusted & 161 & 1,682.2 & $-$55.2 & 26.8 & 52.8 \\
\bottomrule
\end{tabular}
\par\medskip
\begin{minipage}{\linewidth}\footnotesize
Window size refers to the NCC support neighborhood; the \(3 \times 3\) Sobel derivative operators were unchanged. All settings shared the geometry and initial correspondence predictions established using anchor pair 11 with a \(51 \times 51\)-pixel support window. The comparison therefore assesses support-window sensitivity within this common initialization. Point acceptance was evaluated separately for each setting, so the evaluated point sets differ. Sphere-fit and residual definitions follow Table~\ref{tab:main_results}. Signed radius differences were calculated before rounding.
\end{minipage}
\endgroup
\end{table}

\begin{table}[htbp]
\centering
\caption{Sensitivity to the number of contributing image pairs for the Boston--Santiago sequence using a \(51 \times 51\)-pixel NCC support window.}
\label{tab:pair_count_sweep}
\begingroup
\small
\setlength{\tabcolsep}{2pt}
\renewcommand{\arraystretch}{1.2}
\begin{tabular}{@{}llrrrrr@{}}
\toprule
Image pairs & Point set & Points & \shortstack{Radius\\(km)} & \shortstack{Signed radius\\difference (km)} & \shortstack{Radial RMS\\(km)} & \shortstack{95th-percentile\\absolute residual (km)} \\
\midrule
1 & All candidates & 7,319 & 1,705.1 & $-$32.3 & 36.7 & 72.9 \\
1 & Trusted & 1,306 & 1,697.7 & $-$39.7 & 33.3 & 64.3 \\
5 & All candidates & 7,319 & 1,677.1 & $-$60.3 & 48.6 & 92.5 \\
5 & Trusted & 689 & 1,701.4 & $-$36.0 & 32.3 & 66.3 \\
9 & All candidates & 7,319 & 1,694.5 & $-$42.9 & 37.5 & 72.2 \\
9 & Trusted & 576 & 1,702.9 & $-$34.5 & 29.0 & 53.5 \\
13 & All candidates & 7,319 & 1,697.7 & $-$39.7 & 36.9 & 73.5 \\
13 & Trusted & 505 & 1,704.1 & $-$33.3 & 26.4 & 52.4 \\
17 & All candidates & 7,319 & 1,695.1 & $-$42.3 & 38.7 & 76.0 \\
17 & Trusted & 399 & 1,706.0 & $-$31.4 & 27.3 & 55.6 \\
21 & All candidates & 7,319 & 1,696.5 & $-$40.9 & 37.7 & 74.1 \\
21 & Trusted & 372 & 1,715.9 & $-$21.5 & 23.9 & 45.7 \\
\bottomrule
\end{tabular}
\par\medskip
\begin{minipage}{\linewidth}\footnotesize
Results refer to the designated canonical subsets, not averages or medians over repeated subset selections. The one-pair reconstruction uses anchor pair 11. Pair count specifies the number of image pairs supplied to profile fusion; the number of valid contributing profiles can vary between reconstructed points. All settings share sequence-level registration, anchor information, and viewing geometry and therefore do not represent independent processing experiments requiring only the stated number of input pairs. Trusted subsets vary between settings. The one-pair and 21-pair entries reproduce the corresponding Boston--Santiago results in Table~\ref{tab:main_results}; the 21-pair entries also reproduce the \(51 \times 51\)-pixel entries in Table~\ref{tab:kernel_sweep}. Sphere-fit and residual definitions follow Table~\ref{tab:main_results}; full-precision results and subset indices are retained in the accompanying evaluation files.
\end{minipage}
\endgroup
\end{table}

\newpage
\subsection*{Software implementation and reproducibility}

The reconstructions and quantitative evaluations reported here were generated using the Python implementation provided with the accompanying code and data \cite{moon_stereo_data_code}. Separate entry scripts support the two individual-pair configurations and the Boston--Santiago sequence parameter study. A common evaluation script was used to calculate sphere-fit parameters and residual statistics for the exported candidate and trusted point sets.
The processing configurations document the input images, acquisition times, adopted observing locations, camera parameters, reference geometry, and correspondence settings. Ephemeris-derived geometric inputs are retained with the reconstruction configurations so that the reported calculations can be repeated without relying on a new ephemeris query. For the Boston--Santiago sequence, the frame manifest identifies the selected image pairs and the adopted timing information. Intermediate data and checkpoints support inspection of the processing stages and reuse of completed calculations. The accompanying archive provides the inputs used for the reported analyses, the relevant software version and dependency information, processing configurations, and evaluation outputs \cite{moon_stereo_data_code}. Reproduction of the tabulated results requires the same input image products and settings, because changes in image scaling, preparation, or correspondence acceptance can alter both the recovered coordinates and the evaluated point sets. Full-precision numerical outputs are retained alongside the rounded values presented in the manuscript.
CloudCompare was used to visualize the exported point clouds. The quantitative values reported in the tables were calculated using the common Python evaluation procedure described above.  The Python implementation \cite{moon_stereo_data_code} remains the numerical reference for the results reported here.\\
During the development and verification of the Python reconstruction and evaluation software, the large language model (LLM) assistants ChatGPT (OpenAI) and Claude (Anthropic; Claude Opus models, 2026) were used to write, translate from earlier MATLAB versions, review, debug, refactor and document code, and to suggest consistency and plausibility checks. The resulting implementations were reviewed and validated by the authors using unit tests, consistency checks, and comparisons with earlier results. All numerical results reported in this study were obtained by executing the documented reconstruction and evaluation procedures on the observational data. The authors remain responsible for the implementation, scientific methodology and reported results.

\section*{Code availability}

The Python source code used for image preparation, correspondence matching, three-dimensional reconstruction, and quantitative evaluation is publicly available in the Zenodo repository \cite{moon_stereo_data_code}. The repository includes the processing configurations, required dependencies, and instructions for reproducing the results reported in this study.

\section*{Data availability}

The image data used for the three observing configurations, including the 21 selected Boston--Santiago stereo pairs, together with the corresponding processing configurations, reconstruction results, and evaluation data, are publicly available in the Zenodo repository \cite{moon_stereo_data_code}.

\bibliography{Bib_Moon_3D}

\section*{Acknowledgements}
This work has been supported by the German Federal Ministry of Research, Technology and Space (BMFTR) within the Research Program Quantum Systems, program ’3DVens’ under the project number 13N16890/01N123013C. We thank Kelly Clitheroe for allowing us to use her lunar image acquired in Clifton Springs, Australia. We thank Carlos Z\'u\~niga Ibarra and Consuelo Duarte P\'erez for recording the Santiago sequence. Y.Z. thanks Huanyu Ren for the conversation that sparked the idea for Earth is the Oldest Stereoscope.

\section*{Author contributions statement}

Z.I., Y.Z., U.A., and A.W.S. contributed to the conception and design of the study. U.A. and Y.Z. contributed to data acquisition. Y.Z. conceived the artwork, initiated and coordinated the Boston--Santiago observations, and recorded the Boston sequence. Y.Z., Z.I., and A.W.S. developed the image-processing and reconstruction software and performed the data analysis. E.M. contributed to the software implementation. Y.Z., Z.I., and A.W.S. drafted and revised the manuscript. C.F., U.A. and M.K. interpreted the data and the work-flow and reviewed the manuscript. All authors reviewed and approved the final version of the manuscript.

\section*{Declaration}
\textbf{Competing interests}
The authors declare no competing interests. \\
\textbf{AI use declaration}
ChatGPT (OpenAI) and Claude (Anthropic) were used to assist with software development (see Methods), language editing, manuscript organization, the formulation and revision of selected text passages, and the critical review of draft versions, including suggestions for additional analyses and plausibility checks. All AI-assisted suggestions incorporated into the study were evaluated by the authors. All scientific interpretations, analyses and conclusions were reviewed and approved by the authors, who take full responsibility for the content of this manuscript.

\end{document}